\documentclass[showpacs,amsmath,amssymb,aip,jcp,superscriptaddress,reprint]{revtex4-2}
\usepackage[tight,TABTOPCAP]{subfigure}
\usepackage[usenames, dvipsnames]{color}
\usepackage{natbib}
\usepackage[utf8]{inputenc}
\usepackage{textcomp}
\usepackage[english]{babel}
\usepackage{amsmath}
\usepackage{amsfonts}
\usepackage{amssymb}
\usepackage{makeidx}
\usepackage{graphicx}
\usepackage{lipsum}
\usepackage{tikz}
\usepackage{hyperref}
\usepackage[ruled,vlined]{algorithm2e}
\usepackage{comment}

\begin{document}

\title{VECI: Variable-composition Equilibrium by Chemical-Potential Iteration}

\author{Diego Veloza-Diaz} 
\email{dvelozad@uni-mainz.de}
\affiliation{Max Planck Institute for Polymer Research, 
Ackermannweg 10, 55128, Mainz, Germany}
\affiliation{Institut f\"ur Physik, Johannes Gutenberg-Universit\"at Mainz, Staudingerweg 9, 55128 Mainz, Germany}
\author{Mauricio Sevilla}
\affiliation{Max Planck Institute for Polymer Research, Ackermannweg 10, 55128, Mainz, Germany}
\author{Luis A. Baptista}
\affiliation{Max Planck Institute for Polymer Research, Ackermannweg 10, 55128, Mainz, Germany}
\author{Nancy C. Forero-Martinez} 
\affiliation{Max Planck Institute for Polymer Research, 
Ackermannweg 10, 55128, Mainz, Germany}
\author{Robinson Cortes-Huerto}
\email{corteshu@mpip-mainz.mpg.de}
\affiliation{Max Planck Institute for Polymer Research, Ackermannweg 10, 55128, Mainz, Germany}
\affiliation{Present address: DWI – Leibniz Institute for Interactive Materials, Department of Physics, RWTH Aachen University, Forckenbeckstr. 50, 52074 Aachen, Germany}

\date{\today}

\setlength{\parindent}{0pt}

\begin{abstract}
Determining chemical equilibrium in dense molecular liquids requires accounting for intermolecular interactions and changes in chemical composition. We introduce VECI (Variable-composition Equilibrium by Chemical-Potential Iteration), a method that combines Hamiltonian adaptive-resolution simulations with particle exchange through simplified reservoirs to determine equilibrium compositions without explicit reaction moves. We validate VECI for a reversible isomerisation reaction against independent chemical-potential calculations and show how preferential solvent interactions shift the equilibrium in binary mixtures. We then consider molecular association at controlled pressure, demonstrating that intermolecular interactions can compensate for an unfavourable ideal association contribution. The excess contribution depends predominantly on solvent composition and is approximately independent of the internal bond energy over the conditions investigated. These results establish VECI as an approach for investigating chemical equilibrium in nonideal liquids, with potential applications to reversible molecular association and assembly.
\end{abstract}

\maketitle

\section{Introduction}

Chemical equilibrium in molecular liquids plays an important role in reversible molecular association, supramolecular assembly, and the formation of polymer networks with reversible bonds \cite{Stukalin2013,Karatrantos2024}. In these systems, the relative stability of bound and unbound species depends not only on their internal interactions but also on the surrounding molecular environment. In particular, solvent composition and density can modify association free energies and, in turn, shift the equilibrium between molecular states \cite{Driver2020,Wrthner2021}. A molecular description of these effects requires determining the chemical potentials of the reacting species while accounting for their interactions with the environment.

Molecular simulations provide a route to investigate chemical equilibrium by explicitly accounting for intermolecular interactions. However, conventional molecular dynamics simulations generally fix the number of particles of each species and cannot directly sample changes in chemical composition. Reaction ensemble Monte Carlo methods address this limitation by introducing trial moves that transform reactants into products according to the reaction stoichiometry \cite{Smith1994,Turner_etal_MolSim2008}. Modern approaches combine molecular dynamics with kinetic Monte Carlo to model chemical reactions and their kinetics, as KIMMDY recently demonstrated \cite{Hartmann2026}. Alternatively, Smith and Qi introduced the reaction ensemble molecular dynamics (ReMD) method \cite{Smith_Qi_ACSCentSci2018}, which determines equilibrium compositions through iterative Gibbs free-energy minimisation using chemical potentials obtained from molecular simulations. This approach avoids explicit reaction moves, but requires repeated chemical-potential calculations, which can be computationally demanding in dense multicomponent liquids.

In this spirit, we introduce VECI: Variable-composition Equilibrium by Chemical-potential Iteration, a method to determine chemical equilibrium in reactive molecular liquid mixtures without explicit reaction moves. VECI follows the chemical-potential-based minimisation strategy introduced by Smith and Qi \cite{Smith_Qi_ACSCentSci2018}, but differs in how it evaluates chemical potentials and implements composition changes. By combining the Hamiltonian adaptive resolution simulation method (H-AdResS) \cite{Potestio_Monte2013,Potestio_Hamiltonian2013,Baptista2021} with particle exchange in simplified reservoirs \cite{cortes2020,Sevilla2025}, the method provides a single simulation framework in which the chemical potentials of the reacting species are determined and their populations adjusted iteratively. This avoids explicit reaction moves in the interacting liquid and allows the equilibrium composition to be determined without scanning the full composition space.

We first validate the method for a reversible isomerisation reaction ($A\rightleftharpoons B$), recovering the equilibrium composition from arbitrary initial conditions. We then investigate the effect of preferential solvation on the same reaction in a binary solvent, showing how the equilibrium shifts between $A$ and $B$ as the solvent composition changes. Finally, we consider an association reaction $A+B\rightleftharpoons AB$, in which solvent interactions favour the formation of the bound species even when the intrinsic binding contribution is unfavourable. These results demonstrate VECI's applicability to different reaction stoichiometries and illustrate how the molecular environment can determine the equilibrium composition of reacting liquid mixtures.

\section{VECI}

Consider a liquid system at constant temperature $T$ and pressure $P$ composed of $N_{\rm tot}=\sum_i^{N_{\rm s}}N_i$ molecules distributed among $N_{\rm s}$ species, with $N_i$ being the number of molecules of species $i$. A reversible chemical reaction occurs, such that
\begin{equation}\label{eq:chem_reac}
\sum_{i=1}^{N_{\rm s}}\nu_{i}A_{i} = 0\, ,
\end{equation}
with $A_i$ and $\nu_i$ denoting the chemical formula and the stoichiometric coefficient of species $i$, respectively. We use the convention $\nu_i < 0$ and $\nu_i > 0$ for reactants and products, respectively. The progress of the reaction is described by the reaction extent $\xi$, defined such that
\begin{equation}
    N_{i} = N_{i}^{\circ} + \nu_i \xi\, ,
\end{equation}
with $N_{i}^{\circ}$ the number of molecules of species $i$ at an arbitrary initial state.  The system's Gibbs free energy can be written as
\begin{equation}\label{eq:GibbsFE}
    G(T,P;\{ N_i \}) = \sum_{i=1}^{N_{\rm s}}N_{i}\mu_{i}(T,P;\{ x_i \})\, ,
\end{equation}
with $\mu_i$ being the chemical potential,  $x_i = N_i / N_{\rm tot}$ the mole fraction. The partial derivative of the Gibbs free energy with respect to the extent of the reaction gives
\begin{equation}\label{eq:dGFE}
    \Delta_{\rm r} G \equiv \left( \frac{\partial G}{\partial \xi}\right)_{T,P} = \sum_{i=1}^{N_{\rm s}} \nu_i \mu_i\, ,
\end{equation}
which, at chemical equilibrium, satisfies the condition $\Delta_r G = 0$. The goal of VECI is to determine the composition satisfying this condition. 

Rather than evaluating the Gibbs free energy over a multidimensional composition space, VECI constructs a sequence of trial compositions, denoted by the letter $k$, that evolve along the stoichiometric reaction coordinate, namely
\begin{equation}
N_i^{(k+1)}=N_i^{(k)}+\nu_i\delta\xi^{(k+1)}\, ,
\label{eq:update}
\end{equation}
where $\delta\xi^{(k+1)}$ is the reaction-extent correction used to generate the next trial composition. The reaction Gibbs free energy at the current composition is evaluated directly from the molecular chemical potentials,
\begin{equation}
\Delta_{\rm r}G^{(k)}=\sum_{i=1}^{N_{\rm s}}\nu_i \mu_i^{(k)}\, .
\label{eq:DGk}
\end{equation}
Using that $\mu_i = \mu_i^\circ + k_{\rm B}T \ln \gamma_i x_i$, with $\mu_i^\circ$ the reference chemical potential and $\gamma_i$ the activity coefficient, one obtains
\begin{equation}
\Delta_{\rm r}G^{(k)}=\Delta_{\rm r}G^\circ+k_{\rm B}T\ln Q^{(k)}\, ,
\label{eq:DGQ}
\end{equation}
with $Q^{(k)}=\prod_{i=1}^{N_{\rm s}}
\left(\gamma_i^{(k)}x_i^{(k)}\right)^{\nu_i}$ the reaction quotient and $\Delta_{\rm r}G^\circ = \sum_{i=1}^{N_{\rm s}} \nu_i \mu_i^\circ$ the standard reaction Gibbs free energy. 

\begin{figure*}[t]
\centering
\begin{tikzpicture}
  \node[anchor=south west,inner sep=0] (flow) at (0,0)
       {\includegraphics[width=\textwidth]{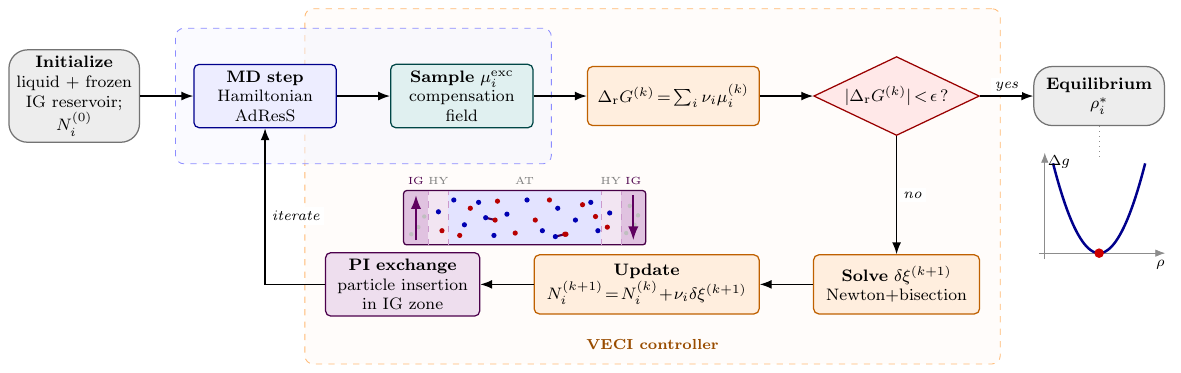}};
  \node[anchor=south west,inner sep=0] (exch)
       at ([xshift=0.0\textwidth,yshift=-0.02\textwidth]flow.south west)
       {\includegraphics[width=0.205\textwidth]{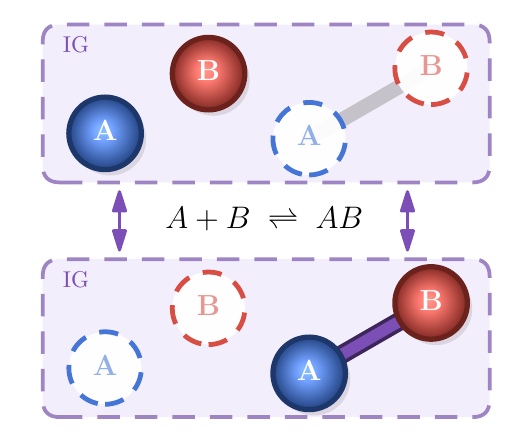}};
  \node[font=\small,anchor=north west] at ([xshift=1mm,yshift=-1mm]flow.north west) {(a)};
  \node[font=\small,anchor=south west] at ([xshift=0.5mm,yshift=0.8mm]exch.north west) {(b)};
\end{tikzpicture}
\caption{The VECI iteration. \textbf{(a)} H-AdResS runs continuously; upon enforcing a reference pressure in the atomistic region, every $n_{\rm avg}$ steps the excess chemical potentials $\mu_i^{\rm exc}$ are calculated. Every $n_{\rm freq}$ steps the controller forms the reaction driving force $\Delta_r G^{(k)}=\sum_i \nu_i \mu_i^{(k)}$ (Eq.~\eqref{eq:DGk}); if $|\Delta_r G^{(k)}| > 0$, VECI solves for the extent of reaction $\delta \xi^{(k+1)}$ (Eq.~\eqref{eq:VECI}), and shifts the number of molecules by $\nu_i\delta \xi^{(k+1)}$ by \textit{freezing/releasing} reservoir molecules in the ideal-gas (IG) zone. The loop repeats until $|\Delta_r G^{(k)}| < \epsilon$, where $\
\epsilon$ is the convergence tolerance, yielding the converged equilibrium composition. \textbf{(b)}~Schematics of the coupled particle insertion/release in the IG zone for the $A+B\rightleftharpoons AB$ reaction: a microstate with active free monomers $A, B$ and a frozen dimer $AB$ is swapped against the complementary microstate (frozen monomers, active dimer), conserving mass. Filled spheres denote active (interacting) molecules, and dashed outlines denote frozen reservoir molecules.}
\label{fig:flow}
\end{figure*}

To determine the composition of the next trial iteration $(k+1)$, VECI constructs a local predictor based on the thermodynamic state sampled at iteration $(k)$. Following the iterative ideal-solution approximation introduced by Smith and Qi \cite{Smith_Qi_ACSCentSci2018}, we assume that the activity coefficients vary negligibly during a single composition update, i.e. $\gamma_i^{(k+1)} \simeq \gamma_i^{(k)}$. We emphasise that this approximation is used only to determine a $\delta \xi^{(k+1)}$ and does not imply that the activity coefficients remain constant throughout the iterative procedure. Imposing the chemical-equilibrium condition at the trial composition gives
\begin{equation}
0 \simeq \Delta_{\rm r}G^\circ + k_{\rm B}T \ln Q^{(k+1)}\, .
\end{equation}
Subtracting Eq.~(\ref{eq:DGQ}) from the above expression yields
\begin{equation}
\exp \left(-\frac{\Delta_{\rm r}G^{(k)}}{k_{\rm B}T}\right)=\frac{Q^{(k+1)}}{Q^{(k)}}\simeq \prod_{i=1}^{N_{\rm s}}\left(\frac{x_i^{(k+1)}}{x_i^{(k)}}\right)^{\nu_i}\, .
\label{eq:Qratio}
\end{equation}
The trial mole fractions are
\begin{equation}
x_i^{(k+1)}=\frac{N_i^{(k)}+\nu_i\delta\xi^{(k+1)}}{N_{\rm tot}^{(k)}+\delta\xi^{(k+1)}\displaystyle\sum_{j=1}^{N_{\rm s}}\nu_j}\simeq \frac{N_i^{(k)}+\nu_i\delta\xi^{(k+1)}}{N_{\rm tot}^{(k)}}\, ,
\end{equation}
where we assume that the change in the total number of molecules during a single VECI iteration is small compared with the total number of molecules in the system, i.e., $|\delta\xi\sum_i\nu_i|/N_{\rm tot}\ll 1$. This approximation is exact for reactions that conserve the total number of molecules, such as $A\rightleftharpoons B$. For association reactions, the approximation is justified when the composition changes per iteration are small relative to the total system size. Importantly, the chemical potentials are recalculated after each composition update, accounting for changes in the species densities and intermolecular interactions. Thus, the approximation predicts only the next trial composition, while convergence is determined by the reaction Gibbs free energy evaluated at the updated state. Within this approximation, the extent of the reaction correction is obtained from the scalar nonlinear equation
\begin{equation}
\exp\left(-\frac{\Delta_{\rm r}G^{(k)}}{k_{\rm B}T}\right)\\
=\prod_{i=1}^{N_{\rm s}}\left[\frac{N_i^{(k)}+\nu_i\delta\xi^{(k+1)}}{N_i^{(k)}}\right]^{\nu_i}\, .
\label{eq:VECI}
\end{equation}
The resulting composition is imposed on the system, the chemical potentials are recomputed, and the procedure is repeated until
\begin{equation}
\left|
\Delta_{\rm r}G^{(k)}
\right|
<
\epsilon\, ,
\end{equation}

where $\epsilon$ is a pre-decided convergence tolerance. We emphasise here that VECI's convergence depends on the total Gibbs free energy being convex with a global minimum. This condition limits VECI's applicability to single-phase reactions at constant temperature and pressure, in systems where the excess Gibbs free energy is small relative to the ideal entropy of mixing (See Supporting Information, Sec.~\ref{sec:convex}).

Implementing VECI requires two essential operations: determining the chemical potentials of the reacting species and efficiently adjusting the system's composition. We address both using Hamiltonian adaptive-resolution simulations (H-AdResS) \cite{Potestio_Hamiltonian2013,Potestio_Monte2013,Heidari_Spatially2018,Baptista2021}, combined with particle insertion and removal (PI) \cite{cortes2020,Sevilla2025}. In H-AdResS, a fully interacting atomistic region is coupled to a reservoir of ideal-gas particles, with a thermodynamic compensation field that accounts for the difference in free-energy between the two representations, ensuring global thermodynamic translational invariance \cite{Everaers2016}. This framework provides access to the chemical potentials of the reacting species, while particle insertion and removal in the reservoir allow their populations to be adjusted without explicit reaction moves.

Because the chemical potential of the ideal gas is known, the chemical potential of the atomistic system is determined automatically. That is, H-AdResS gives the excess chemical potential of the atomistic system with respect to the ideal particle representation $\mu^{\rm exc}_{i}$, and the chemical potential is obtained from the expression
\begin{equation}
\mu_i = k_{\rm B}T\ln\!\left(\rho_i\Lambda_i^3\right) + \mu_i^{\rm exc} + \mu_i^{\rm int},
\label{eq:mu}
\end{equation}
with $\rho_i$ the number density, $\Lambda_i = h/\sqrt{2\pi m_i k_{\rm B}T}$ the thermal de Broglie wavelength, and $\mu_i^{\rm int} = -k_{\rm B}T\ln q_i^{\rm int}$ a contribution to the chemical potential derived from the internal degrees of freedom, $q_i^{\rm int}$ being the (dimensionless) internal partition function. Furthermore, in H-AdResS+PI, the low complexity of the reservoir particles enables efficient sampling of the composition space. In practice, this is done by \textit{freezing/releasing} ideal particles according to the rule in Eq.~\eqref{eq:update}. 

Fig.~\ref{fig:flow} presents a schematic of the VECI protocol. The procedure starts by considering the system at an initial concentration and target pressure (See Figure \ref{fig:flow} (a)). After an equilibration cycle using conventional molecular dynamics in the NPT ensemble, we use the final configuration to run an H-AdResS simulation to compute the chemical potential of all species in the system. The pressure in the atomistic region of the simulation box is enforced by a lateral barostat. With pressure controlled and chemical potentials known, we can verify whether the reaction Gibbs free energy is at a minimum and the system is at equilibrium. If not, we use the current system composition to iteratively obtain a target composition, easily adjusted in the ideal particle reservoir, for which a new H-AdResS calculation yields the target chemical potential. This procedure is repeated until convergence.

\begin{figure}[t]
\centering
\includegraphics[width=\columnwidth]{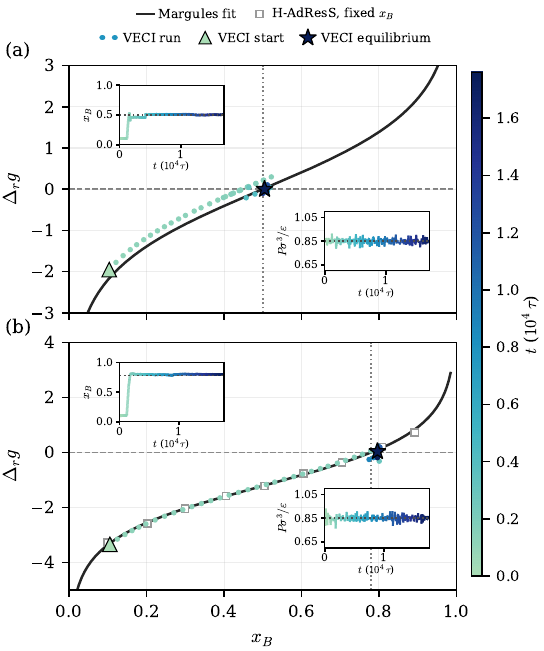}
\caption{Reduced reaction free energy $\Delta_r g$ vs $x_B$ for an $A,\, B$ mixture, at $k_{\rm B}T=0.8\,\varepsilon$, in which the reversible reaction $A \rightleftharpoons B$ takes place at constant pressure $P^*=0.85\,\varepsilon\sigma^{-3}$. \textbf{(a)} Symmetric, $\varepsilon_A=\varepsilon_B=\varepsilon$, and \textbf{(b)} asymmetric , $\varepsilon_A=\varepsilon$, $\varepsilon_B=1.2\varepsilon$ cases are considered. The black solid line is the Margules curve, Eq.~\eqref{eq:DMarg}: exact in the symmetric case (a), $C=W=0$; in (b) it is fitted to nine H-AdResS simulations at fixed composition (open squares) brought to $P^*$, $C=-1.22$, $W=0.08$, and the two-parameter Margules form reproduces all nine within their uncertainties ($\chi^2=2.9$). Circles follow a single VECI run. Insets: composition (top left) and pressure (bottom right) of the atomistic region vs time, using the same colour scale; the pressure is shown as averages over $80\,\tau$ and the dotted line marks $P^*$. Symmetric (a): VECI reaches $x_B^*=0.504\pm0.006$, $\Delta_r g=0.00\pm0.02$, against the exact $x_B^*=0.50$. Asymmetric (b): VECI, which samples its own excess chemical potentials and does not use the fixed-composition runs, reaches $x_B^*=0.790\pm0.006$ and $\Delta_r g=0.04\pm0.04$, compared with the Margules zero at $x_B^*=0.779\pm0.006$.
}
\label{fig:gx}
\end{figure}

\section{Results}

To validate VECI and investigate the solvent's influence on chemical reaction equilibrium in molecular liquid mixtures, we consider multicomponent liquid systems containing reactive species ($A,\, B,\, AB$) and unreactive solvent particles. We describe intermolecular interactions using the truncated and shifted Lennard-Jones potential with cutoff radius $r_{\rm c}=2.5\,\sigma$. The parameters $\sigma$, $\varepsilon$, and $m$ define the units of length, energy, and mass, respectively; time, temperature, and pressure units can be derived from these. All species carry $m_{i}=m$ and $\sigma_{ij}=\sigma$, and $\varepsilon_{ij}=\epsilon$ unless otherwise specified. Unlike pairs are mixed geometrically, so the affinities quoted below are departures from this uniform reference. To give an idea of the system sizes, the isomerisation systems contain $N=15\,753$ interacting particles at a liquid density $\rho\sigma^{3}=0.80$; all systems start from an orthogonal box of $12.81\times12.81\times120\,\sigma^{3}$, elongated along $z$, which is the resolution coordinate of H-AdResS. Periodic boundary conditions are applied along $x$ and $y$, while reflecting walls are located at the $z$ ends (See H-AdResS schematics in Fig.~\ref{fig:flow}). 

The box additionally contains a population of frozen, non-interacting molecules confined to the ideal-gas region, from which the grand-canonical exchange returns/draws molecules when it freezes/releases them.  The atomistic, hybrid, and ideal-gas regions have lengths of $60\,\sigma,\, 15\,\sigma$ and $15\,\sigma$, respectively. We control the samples' temperature with a Langevin thermostat with damping constant $1.0\,\tau$, at $k_{\rm B}T=0.8\,\varepsilon$ for the isomerisation reaction and $k_{\rm B}T=1.5\,\varepsilon$ for the association reaction (see below). We integrate the equations of motion with a time step of $0.004\,\tau$ for the isomerisation reaction and $0.003\,\tau$ for the association reaction, with $\tau=\sigma(m/\varepsilon)^{1/2}$. 

We enforce a constant pressure in the atomistic region by using a lateral barostat: every 500 MD steps, the box lengths along $x$ and $y$ and the molecular positions are rescaled in proportion to the difference between the virial pressure measured in the core of the atomistic region and the target pressure $P^*$, while the $z$ direction, and with it the resolution regions, remain unchanged. The core is the part of the atomistic region more than $5\,\sigma$ away from the hybrid region ($|z|<25\,\sigma$), so that every pair within the cutoff is fully atomistic, and its pressure is the virial pressure averaged over the 500 steps preceding each rescaling. The rescaling factor is $s=1-\gamma(P^*-\bar P)$, with $\gamma$ chosen such that the pressure relaxes over about 5000 steps ($\gamma=0.004\,\sigma^3/\varepsilon$ at $k_{\rm B}T=0.8\,\varepsilon$ and $0.003\,\sigma^3/\varepsilon$ at $1.5\,\varepsilon$), and $|s-1|\le0.002$ per rescaling. Averaged over a sampling window, the core pressure deviates from $P^*$ by at most $0.016\,\varepsilon\sigma^{-3}$ in all runs (standard deviation $0.003$--$0.005\,\varepsilon\sigma^{-3}$). All isomerisation runs use $P^*=0.85\,\varepsilon\sigma^{-3}$ and all association runs $P^*=3.9\,\varepsilon\sigma^{-3}$.

Each VECI run alternates between two types of simulation windows, whose lengths and convergence criteria are specified in Table~\ref{tab:protocol}. Additional simulation parameters are provided in Sec.~\ref{sec:SI_param} of the Supporting Information. During \emph{sampling windows}, the composition is held fixed by disabling particle insertion/removal and composition updates. The H-AdResS thermodynamic force and energy compensation are sampled and updated, allowing $\Delta\mu^{\rm exc}$ to be determined from the accumulated compensation \cite{Baptista2021}. During \emph{update windows}, the compensation is fixed at its average over the accepted sampling windows at the current composition, while reservoir particle exchange, the composition update of Eq.~\eqref{eq:update}, and molecular identity swaps in the atomistic region are enabled. No measurements are collected during these windows. The barostat remains active throughout both stages.

Following a composition change larger than $0.05$, two sampling windows are discarded to allow the system to re-equilibrate. Subsequent composition updates occur after 4, 12, and 28 accepted sampling windows, corresponding to progressively longer sampling intervals of 4, 8, and 16 windows. At the final composition, $\Delta\mu^{\rm exc}$ is estimated by averaging over the accepted sampling windows, with the uncertainty given by the standard error of the mean. Correlations between consecutive windows are negligible, as indicated by their near-zero lag-one correlation. Convergence is reached when the required number of accepted windows, the uncertainty $\sigma(\Delta_r g)$, the condition $|\Delta_r g|<2\sigma(\Delta_r g)$, and the window-averaged pressure in the atomistic core satisfy the criteria in Table~\ref{tab:protocol}. The pressure criterion is satisfied when $|\bar P-P^*|$ is smaller than the prescribed tolerance or twice its standard error, whichever is larger. Runs that do not satisfy these conditions are terminated after the maximum number of cycles.

Each state point is obtained from a single VECI run. As an additional reproducibility check, four independent calculations of the asymmetric $A\rightleftharpoons B$ mixture, using different sampling-window lengths, yielded a spread of $0.012$ in the equilibrium composition $x_B^*$.

\begin{table}[t]
\caption{Essential VECI parameters. The $A\rightleftharpoons B$ column applies both to the neat $A,B$ mixture and to the mixture in the binary solvent $s_1;s_2$. Time intervals are in units of $10^5$ MD steps; the update window is longer (value in brackets) after a composition change larger than $0.05$. $^a$6 in the binary solvent. All other parameters are given in Sec.~\ref{sec:SI_param} of the Supporting Information.}
\label{tab:protocol}
\footnotesize
\setlength{\tabcolsep}{4pt}
\begin{ruledtabular}
\begin{tabular}{lcc}
 & $A\rightleftharpoons B$ & $A+B\rightleftharpoons AB$ \\
\hline
$k_{\rm B}T$ ($\varepsilon$) & $0.8$ & $1.5$ \\
$P^*$ ($\varepsilon\sigma^{-3}$) & $0.85$ & $3.9$ \\
Sampling window & $3$ & $4$ \\
Update window & $0.5$ ($1.5$) & $0.6$ ($2$) \\
Accepted windows (min.) & $8^a$ & $8$ \\
Tolerance $\sigma(\Delta_r g)$ & $0.05$ & $0.15$ \\
Tolerance $|\bar P-P^*|$ ($\varepsilon\sigma^{-3}$) & $0.03$ & $0.08$ \\
\end{tabular}
\end{ruledtabular}
\end{table}

\subsection{$A \rightleftharpoons B$}

To benchmark that VECI finds the expected equilibrium condition, we first focus on binary liquid mixtures $A-B$. We use a one-parameter Margules activity model \cite{Margules1895} that gives the activity coefficients of real liquid mixtures as $\ln \gamma_A=W x_{B}^2$ and $\ln \gamma_B=W x_{A}^2$ with $W$ a dimensionless parameter. By introducing this expression into the chemical potential $\mu_i = \mu_i^{\rm pure}+k_{\rm B}T \ln x_i \gamma_i$, with $\mu_i^{\rm pure}$ the pure-component reference chemical potential, and using Eq.~\eqref{eq:dGFE}, we obtain 

\begin{equation}\label{eq:DMarg}
\begin{split}
    &\Delta_r g(x_B) \equiv \frac{\Delta_r G (x_B)}{k_{\rm B}T} \\
    &= C + \ln\left( \frac{x_B}{1-x_B}\right) + W(1-2x_B)\, ,
\end{split}
\end{equation}

where C is the reference offset. In terms of the excess chemical potential Eq.~\eqref{eq:mu}, and using that $\mu_i^{\rm int}$ is the same for both species, we obtain 

\begin{equation}
\Delta_r g (x_B) = \frac{\Delta \mu^{\rm exc}}{k_{\rm B}T} +\ln \left(\frac{x_B}{1-x_B}\right)\, , 
\end{equation}

with $\Delta \mu^{\rm exc} = \mu_{B}^{\rm exc}-\mu_{A}^{\rm exc}$. The comparison between these two expressions enables the identification 

\begin{equation}
    \frac{\Delta \mu^{\rm exc}}{k_{\rm B}T} = C + W(1-2x_B)\, .
\end{equation}

The H-AdResS method can efficiently calculate $\Delta \mu^{\rm exc}$. A fitting procedure using different concentrations $x_B$ is used to find $C$ and $W$ and therefore $\Delta_r g(x_B)$. Hence, VECI validation consists of verifying that the method follows this curve and stops at equilibrium, i.e., $\Delta_r g(x_B^*)=0$ with $x_B^*$ the target concentration. 

Consider the reversible chemical reaction $A \rightleftharpoons B$ in the symmetric case $\varepsilon_A=\varepsilon_B=\varepsilon$. Thus, $C=W=0$ and the equilibrium concentration corresponds to $x_{A}^*=x_{B}^*=0.5$. Figure~\ref{fig:gx}(a) shows a single VECI run starting from $x_B=0.10$. With the excess chemical potentials sampled at the initial composition, the first iteration brings the system to $x_B=0.46$; after re-sampling at this composition, a second iteration gives $x_B=0.51$, and further sampling there leads to $x_B^*=0.504\pm0.006$, where $\Delta_r g=0.00\pm0.02$, i.e., the condition $\Delta_r g (x_B^*)=0$ within statistical uncertainty. VECI's minimisation procedure follows the curve given by the Margules activity model Eq.~\eqref{eq:DMarg}. The inset in Figure~\ref{fig:gx}(a) shows that the composition is within $0.01$ of its final value after $6\times 10^{3}\,\tau$, and the whole run takes $1.7\times 10^{4}\,\tau$. 

Next, we consider the reversible chemical reaction $A \rightleftharpoons B$ in the asymetric case $\varepsilon_{A}=\varepsilon$, $\varepsilon_{B}=1.2\varepsilon$. In this case, the equilibrium is unknown a priori and is thus reconstructed by calculating $\Delta \mu^{\rm exc}$ in H-AdResS simulations at nine fixed concentrations, brought to the same pressure $P^*$. Like in the previous case, $\Delta \mu^{\rm exc}(x_B)$ allows us to obtain $C$ and $W$, and subsequently $\Delta_r g(x_B)$, which is presented in Figure~\ref{fig:gx}(b)--black solid line. The Margules form describes all nine simulations within their uncertainties, and the curve reaches $\Delta_r g (x_B^*)=0$ at $x_B=0.779\pm0.006$. VECI does not use these simulations: starting from $x_B=0.10$, a single iteration brings the system to $x_B=0.80$, and re-sampling around this value yields $\Delta_r g=0.04\pm0.04$ at $x_B^*=0.790\pm0.006$. The interpolated value and VECI's result agree within their combined statistical uncertainty, which provides a basis for applying our approach to more complex systems.

Regarding the computational cost, the VECI run in Figure~\ref{fig:gx}(b) takes $1.8\times10^{4}\,\tau$ in total. Its first sampling and update cycle, lasting $1.8\times10^{3}\,\tau$, already brings the composition to within $0.02$ of the final value; the remaining time reduces the statistical uncertainty of $x_B^*$, which decreases as the inverse square root of the sampling time. The nine fixed-composition simulations used for the Margules fit, $8\times10^{3}\,\tau$ each, add up to $7.2\times10^{4}\,\tau$ and locate the zero of $\Delta_r g$ with the same uncertainty. For this simple example, where a complete exploration of the composition space is still feasible, VECI determines the equilibrium composition in about four times less simulation time than the \textit{brute force} approach. The advantage relies on VECI sampling around the equilibrium state, whereas the fixed-composition route must compute the full $\Delta_r g(x_B)$ curve to identify its minimum.

To investigate the effect of the solvent on the reaction yield, we include a binary solvent $s_1;s_2$ composed of identical particles in the original $A,\, B$ mixture. In this example, we tune the interactions with the reactants and products using the parameters $\varepsilon_{s_2-A}$ and $\varepsilon_{s_1-B}$, which we set equal. In particular, increasing $\varepsilon_{s_1-B}$ increases the product-solvent affinity. We consider 13 solvent concentrations spanning the range 0.1--0.9, all at the same pressure $P^*=0.85\,\varepsilon\sigma^{-3}$.  

\begin{figure}[t]
\centering
\includegraphics[width=\columnwidth]{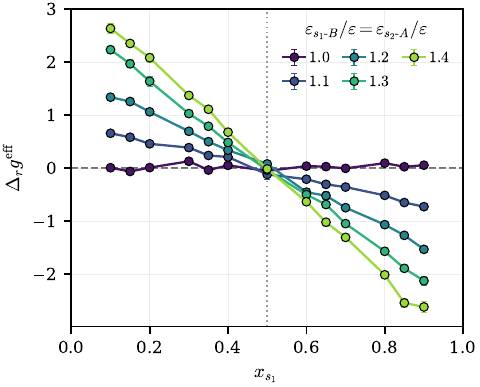}
\caption{Solvent effect on the $A\rightleftharpoons B$ chemical equilibrium. Reduced effective reaction free energy $\Delta_r g^{\rm eff}=-\ln(\rho_B^*/\rho_A^*)=(\mu_B^{\rm exc}-\mu_A^{\rm exc})/k_{\rm B}T$ from VECI runs at constant pressure $P^*=0.85\,\varepsilon\sigma^{-3}$ versus solvent-1 fraction $x_{s_1}$ with varying solvent affinity $\varepsilon_{s_1-B}=\varepsilon_{s_2-A}$ between $1.0\varepsilon$ and $1.4\varepsilon$. The $\varepsilon_{s_1-B}=\varepsilon_{s_2-A}=\varepsilon$ curve indicates the no-preferential-affinity case, and it is therefore close to zero. Stronger solvent affinity increases the equilibrium density shift, and all curves pass through zero at $x_{s_1}=0.5$. Error bars (standard errors over the sampling windows of each run, at most $0.1$) are comparable to the symbol size.}
\label{fig:family}
\end{figure}

The effect of solvent composition on chemical equilibrium can be interpreted as the difference between the excess chemical potentials of the reacting species. For the reaction $A\rightleftharpoons B$, assuming identical ideal and intrinsic reference contributions, the equilibrium condition gives $\Delta_r g^{\rm eff}\equiv-\ln(\rho_B^*/\rho_A^*)=(\mu_B^{\mathrm{exc}}-\mu_A^{\mathrm{exc}})/k_{\rm B}T$. Thus, the equilibrium composition directly reflects the relative stabilisation of A and B by the molecular environment. Figure \ref{fig:family} shows that increasing the solvent concentration $x_{s_1}$ shifts the equilibrium toward B, with the magnitude of the shift depending on the solvent–reactant affinities. The sign change in $\Delta_r g^{\rm eff}$ indicates a solvent-driven reversal of the relative thermodynamic preference between A and B, illustrating how preferential solvent interactions determine the equilibrium composition of a reacting mixture.

\subsection{$A+B\rightleftharpoons AB$}

Finally, to investigate how the molecular environment affects association reactions, we consider a liquid mixture of species $A$, $B$, $AB$, and a solvent $S$, where the reversible reaction $A+B\rightleftharpoons AB$ occurs. We consider six solvent mole fractions, $x_S=0.25,\,0.35,\ldots,0.75$, all at the same pressure $P^*=3.9\,\varepsilon\sigma^{-3}$. The bound species $AB$ is represented by two particles connected through a harmonic potential, $U_{\rm bind}(r)=k(r-r_0)^2/2-D$, where $k=200\,\varepsilon\sigma^{-2}$ is the spring constant, $r_0=1.1\,\sigma$ is the equilibrium bond length, and $D$ is the internal bond-energy offset that controls the energetic contribution to binding. We assume that the solvent has more affinity for the bound species, i.e. $\varepsilon_{S-AB}>\varepsilon_{S-A/B}$, allowing us to investigate how intermolecular interactions affect bound-species equilibration.

To separate the internal-bond contribution from intermolecular interactions, we first consider the ideal association reaction. The internal partition function of $AB$ is given by

\begin{equation}
    q_{AB}^{\rm int} = \frac{4\pi}{\Lambda_{\rm rel}^3}{\rm{e}}^{D/k_{\rm B}T}I_{\rm bind}\, ,
\end{equation}

with $\Lambda_{\rm rel}=h/(2\pi m k_{\rm B}T)^{1/2}$ with $m=m_A m_B/(m_A+m_B)$ the reduced mass of the pair, and 

\begin{equation}
    I_{\rm{bind}}=\int_0^{\infty} dr\, r^2 \exp(-k(r-r_0)^2/2k_{\rm B}T)\, ,
\end{equation}

is the configurational contribution to the binding partition function. This integral can be evaluated analytically, as shown in the Supporting Information (Sec.~\ref{sec:bind}). Using the relation between the translational and relative thermal wavelengths, the ideal association coefficient becomes $K^{\rm id}=4\pi e^{D/k_{\rm B}T}I_{\rm bind}$. At chemical equilibrium, the association coefficient obtained from the species concentrations satisfies $\rho_{AB}^*/\rho_A^*\rho_B^*
=K^{\rm id}\exp(-\beta\Delta\mu^{\rm exc})$,  where $\Delta\mu^{\rm exc}=\mu_{AB}^{\rm exc}-\mu_A^{\rm exc}-\mu_B^{\rm exc}$ accounts for intermolecular interactions. The superscript $*$ means that $\rho^*$ is the equilibrium density. 

This relation allows us to separate the ideal and excess contributions to the association equilibrium. We define the reduced effective association free energy as

\begin{equation}
    \Delta_r g^{\rm eff} = -\ln \left(  \frac{\rho_{AB}^*\rho^{\circ}}{\rho_A^* \rho_B^*} \right) = \Delta_r g^{\rm id} + \Delta_r g^{\rm exc}\, ,
\end{equation}

with ideal and excess contributions given by $\Delta_r g^{\rm id}=-\ln(K^{\rm id}\rho^\circ)$ and $\Delta_r g^{\rm exc}
=-\ln(\rho_{AB}^*/\rho_A^*\rho_B^* K^{\rm id} )$, respectively. Here, $\rho^\circ=\sigma^{-3}$ is the reference density, with $\sigma$ the Lennard-Jones length scale. The ideal contribution depends on the internal bond parameters, whereas the excess contribution accounts for intermolecular interactions at the equilibrium composition. A negative excess contribution indicates that these interactions favour $AB$ formation relative to the ideal reference.

\begin{figure}
\centering
\includegraphics[width=\columnwidth]{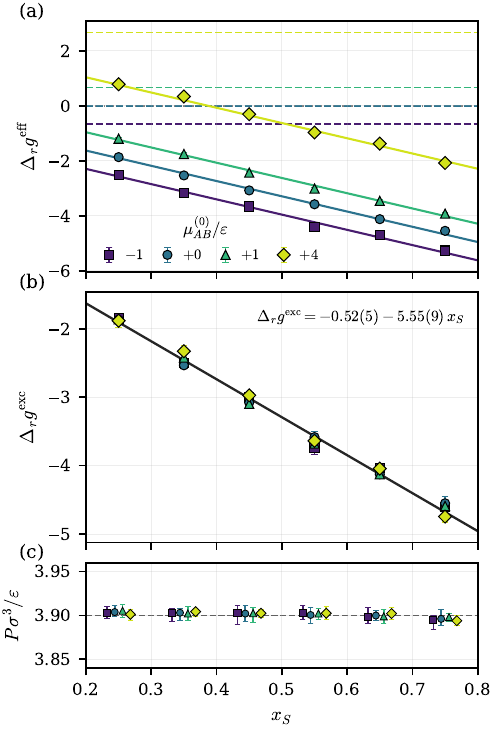}
\caption{Decomposition of the association free energy along the solvent mole fraction $x_S$ at constant pressure $P^*=3.9\,\varepsilon\sigma^{-3}$ ($\varepsilon_{S\text{-}AB}=1.5\varepsilon$, single solvent $S$, $k_{\rm B}T=1.5\,\varepsilon$). \textbf{(a)} Effective reaction free energy $\Delta_r g^{\rm eff}=\Delta_r g^{\rm id}+\Delta\mu^{\rm exc}/k_{\rm B}T$ from VECI runs, for four internal bond-energy offsets $D$ (corresponding to $\mu_{AB}^{(0)}$ in the legend). Dashed: $\Delta_r g^{\rm id}$; solid: $\Delta_r g^{\rm id}$ plus the fit of panel (b). \textbf{(b)} Environment part $\Delta_r g^{\rm exc}=\Delta_r g^{\rm eff}-\Delta_r g^{\rm id}$: the lines corresponding to four values of $D$ collapse onto one line (weighted linear fit, given in the panel). \textbf{(c)} Pressure of the atomistic region in each run, averaged over its sampling windows; the bars span the full range of the window averages, and the dashed line marks $P^*$. Error bars: standard error of the mean of $\Delta\mu^{\rm exc}$ over the $n=5$--$11$ independent sampling windows of each run (window-to-window standard deviation divided by $\sqrt{n}$). The weighted linear fit to the 24 runs has $\chi^2=38$ for $24-2=22$ degrees of freedom, i.e., a reduced $\chi^2$ of $1.7$; the fit-parameter uncertainties panel (b) are obtained by bootstrap resampling of the 24 runs.}
\label{fig:dg}
\end{figure}

We use this decomposition to examine how solvent composition and the bond parameter $D$ influence association. We consider four values of $D$: -0.8005 $\varepsilon$, -1.8005 $\varepsilon$, -2.8005 $\varepsilon$ and -5.8005 $\varepsilon$, corresponding to $\mu_{AB}^{(0)}\equiv k_{\rm B}T \Delta_r g^{\rm id} =-1,\,0,\,+1$ and $+4\,\varepsilon$. We aim to identify conditions in which the favourable intermolecular contribution compensates for a positive, unfavourable, ideal association free energy. Figure \ref{fig:dg}(a) shows $\Delta_r g^{\rm eff}$ as a function of the solvent mole fraction for different values of $D$, together with the corresponding ideal contributions. As the solvent fraction increases at constant pressure, the equilibrium shifts toward $AB$, as indicated by increasingly negative $\Delta_r g^{\rm eff}$. More importantly, when association is unfavourable ($\Delta_r g^{\rm id} \ge 0$), solvent interactions compensate, resulting in favourable $AB$ association. For the weakest bond, $\mu_{AB}^{(0)}=+4\,\varepsilon$ ($\Delta_r g^{\rm id}=2.67$), the compensation is only partial at a low solvent fraction: As the solvent concentration increases, $\Delta_r g^{\rm eff}$ changes from positive to negative at $x_S \approx 0.4$, indicating that the preferential interaction of the solvent with the dimer $AB$ increases its concentration at chemical equilibrium. 

Figure \ref{fig:dg}(b) shows $\Delta_r g^{\rm exc}$ as a function of solvent composition for different values of the internal bond-energy offset $D$. Since all values collapse onto the same line within error bars, we conclude that, over the investigated conditions, the excess contribution depends predominantly on solvent composition and shows no significant dependence on $D$. To quantify this collapse, we compare the scatter of the data with their error bars. If $\Delta_r g^{\rm exc}$ does not depend on $D$, the four runs at a given $x_S$ are four measurements of the same quantity. For each of the six solvent fractions, we therefore compute the weighted mean of the four runs and the sum of the squared deviations of the runs from this mean, each deviation divided by its error bar. Since the mean is obtained from the same four values, this sum is expected to be about $4-1=3$ when the runs differ only by statistical noise. Summed over the six solvent fractions, we obtain $\chi^2=19.0$, close to the expected $6\times3=18$: the four internal bond-energy offsets agree within their error bars, and $\Delta_r g^{\rm exc}$ is independent of $D$ within statistical precision. The same comparison between the six mean values and the straight line in Figure~\ref{fig:dg}(b) gives $\chi^2=19.1$, compared with the expected $6-2=4$ (six values, two fitted parameters). The means thus deviate systematically from the line, lying above it at the smallest and largest $x_S$ and below it in between, which reveals a weak curvature of $\Delta_r g^{\rm exc}$ in $x_S$. This curvature is the origin of the reduced $\chi^2$ of $1.7$ of the linear fit.

We also report that the solvent effect is robust with respect to the chosen pressure: between $P^*=2\,\varepsilon\sigma^{-3}$ and $5\,\varepsilon\sigma^{-3}$ the change of $\Delta_r g^{\rm exc}$ across the solvent range stays between $-2.5$ and $-2.9$, whereas it vanishes when the solvent has no preferential affinity for $AB$ (Supporting Information, Figure~\ref{fig:SI_robust}).

\section{Conclusions \& Outlook}

In summary, we have introduced VECI, a method to determine chemical equilibrium in molecular simulations without explicit reaction moves. By combining adaptive-resolution simulations with an iterative adjustment of the chemical composition, VECI identifies the equilibrium state from the chemical potentials of the reacting species. We validated the method for a reversible isomerisation reaction, recovering the expected equilibrium composition from different initial conditions. We then showed how preferential solvent interactions shift the equilibrium between reactants and products in a binary solvent. 

For an association reaction, we demonstrated that intermolecular interactions can compensate for an unfavourable ideal association free energy, driving the equilibrium towards the formation of the bound species. Furthermore, the excess contribution to the association free energy was independent of the internal bond energy over the conditions investigated here. We note that the association model represents a minimal system in which the internal binding free energy competes with the relative solvation free energies of the bound and dissociated species. This competition is also relevant to reversible complexation and molecular assembly in nonideal liquid environments. 

The ability to determine chemical equilibrium without explicit reaction moves enables investigation of more complex reacting molecular systems. In particular, VECI could be applied to reversible molecular association and dynamically crosslinked materials, where the equilibrium composition depends on the surrounding solvent and external thermodynamic conditions. Moreover, coupling VECI with more realistic interaction models, including machine-learned interatomic potentials \cite{Jacobs2025}, would extend its applicability beyond the simple molecular systems considered here. A further direction is to investigate chemical reactions under spatially varying or externally driven conditions, which would require extending the present equilibrium formulation to account for reaction kinetics and nonequilibrium effects.\\

\acknowledgments

Scientific discussions with Kurt Kremer, Friederike Schmid, and Pietro Ballone sparked this project. We are grateful for these interactions and thank them for a critical reading of the manuscript. D.V.-D., L.A.B. and R.C.-H. acknowledge funding from the Deutsche Forschungsgemeinschaft (DFG, German Research Foundation) in the framework of the collaborative research centre “Multiscale Simulation Methods for Soft-Matter Systems” (TRR 146) under Project No. 233630050.
D.V.-D. acknowledges the Deutsche Forschungsgemeinschaft (DFG, German Research Foundation) for funding through the research group FOR 2982–UNODE, Project No. 413163866. Simulations have been carried out on the THINC cluster at the Max Planck Institute for Polymer Research and at the Max Planck Computing and Data Facility.

During the preparation of this manuscript, OpenAI's ChatGPT (including GPT-6; accessed between June and December 2026) assisted with language editing, manuscript structure, code debugging, and scientific discussions on the thermodynamic formulation and interpretation of the results. The authors critically reviewed the AI-assisted suggestions and take full responsibility for the scientific content and conclusions.\\

\textbf{Data and Software Availability}

The data supporting the findings of this study are presented in the manuscript and its Supporting Information. Additional numerical data, simulation input files, and analysis scripts are available from the corresponding authors upon reasonable request.

\bibliography{references}


\clearpage

\setcounter{page}{1}
\renewcommand{\thepage}{S\arabic{page}}

\setcounter{equation}{0}
\renewcommand{\theequation}{S\arabic{equation}}

\setcounter{figure}{0}
\renewcommand{\thefigure}{S\arabic{figure}}

\setcounter{table}{0}
\renewcommand{\thetable}{S\arabic{table}}

\setcounter{section}{0}
\renewcommand{\thesection}{S\arabic{section}}

\begin{center}

{\Large\bfseries Supporting Information\par}

{\Large\bfseries
VECI: Variable-composition Equilibrium by Chemical-Potential Iteration
\par}

\vspace{0.5cm}

{\large
Diego Veloza-Diaz$^{1,2}$,
Mauricio Sevilla$^{1}$,
Luis A. Baptista$^{1}$,
Nancy C. Forero-Martinez$^{1}$,
Robinson Cortes-Huerto$^{1,3}$
\par}

\vspace{0.3cm}

{\small
$^{1}$Max Planck Institute for Polymer Research, 
Ackermannweg 10, 55128, Mainz, Germany\\
$^{2}$Institut f\"ur Physik, Johannes Gutenberg-Universit\"at Mainz, Staudingerweg 9, 55128 Mainz, Germany\\
$^{3}$DWI – Leibniz Institute for Interactive Materials, Department of Physics, RWTH Aachen University, Forckenbeckstr. 50, 52074 Aachen, Germany
\par}

\vspace{0.5cm}

\end{center}

\section{Convexity of the Gibbs free energy}\label{sec:convex}

\begin{figure}[htbp]
\centering
\includegraphics[width=\columnwidth]{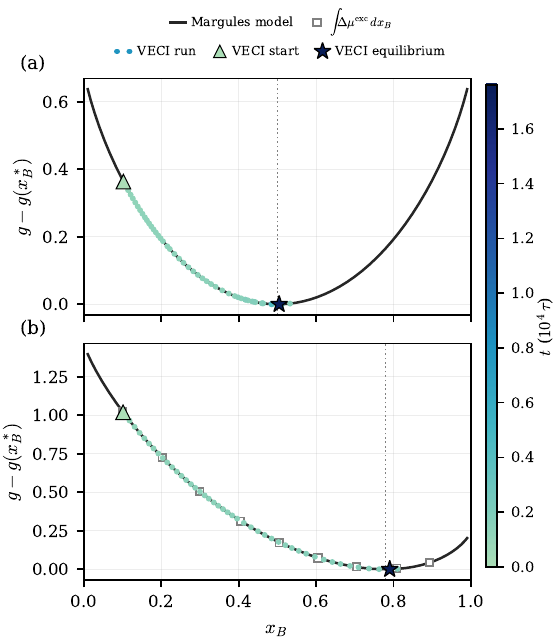}
\caption{Gibbs free energy per molecule in reduced units, measured from its minimum, $g-g(x_B^*)$, versus composition $x_B$ for the $A\rightleftharpoons B$ reaction at constant pressure $P^*=0.85\,\varepsilon\sigma^{-3}$. Solid line: Margules model; dotted line: its minimum. Dots: composition of the atomistic region along the single VECI run of Fig.~\ref{fig:gx}, placed on the curve and coloured by time; triangle: start ($x_B=0.10$); star: VECI equilibrium. \textbf{(a)} Symmetric case, $C=W=0$, minimum at $x_B^*=0.50$. \textbf{(b)} $\varepsilon_B=1.2\varepsilon$, with $C$ and $W$ from the Margules fit; open squares are the numerically integrated $\Delta\mu^{\rm exc}$ of the nine fixed-composition simulations; minimum at $x_B^*=0.779$.}
\label{fig:SI_gx}
\end{figure}

Consider the one-parameter Margules activity model (Ref.~\onlinecite{Margules1895} in the main text) for a binary mixture of species \(A\) and \(B\). The chemical potentials are expressed as

\[
\begin{aligned}
\mu_A &= \mu_A^{\rm pure}
+k_{\rm B}T\ln x_A+k_{\rm B}TWx_B^2,\\
\mu_B &= \mu_B^{\rm pure}
+k_{\rm B}T\ln x_B+k_{\rm B}TWx_A^2,
\end{aligned}
\]

where \(\mu_i^{\rm pure}\) denotes the chemical potential of pure species \(i\) at the same temperature and pressure, and \(W\) is the dimensionless Margules interaction parameter.

Using Eq.~\eqref{eq:GibbsFE}, the reduced Gibbs free energy per particle, \(g=G/(N_{\rm tot}k_{\rm B}T)\), can be written as

\[
\begin{aligned}
g(x_B)={}&\frac{\mu_A^{\rm pure}}{k_{\rm B}T}
+x_B\frac{\mu_B^{\rm pure}-\mu_A^{\rm pure}}{k_{\rm B}T}\\
&+x_B\ln x_B+(1-x_B)\ln(1-x_B)\\
&+Wx_B(1-x_B).
\end{aligned}
\]

The first term is a constant contribution, while the second accounts for the difference between the pure-component chemical potentials. The logarithmic terms describe the ideal entropy of mixing, and the final term represents the excess contribution associated with non-ideal interactions.

For the symmetric mixture considered in the main text, the species have identical interactions, such that \(\mu_A^{\rm pure}=\mu_B^{\rm pure}\) and \(W=0\). The free energy then reduces to

\[
g(x_B)=\frac{\mu_A^{\rm pure}}{k_{\rm B}T}
+x_B\ln x_B+(1-x_B)\ln(1-x_B),
\]

with a minimum at \(x_B^*=0.5\).

For the asymmetric mixture, the equilibrium composition follows from

\begin{equation*}
\begin{split}
&\frac{\partial g}{\partial x_B}
=\frac{\mu_B-\mu_A}{k_{\rm B}T}\\
&=\frac{\mu_B^{\rm pure}-\mu_A^{\rm pure}}{k_{\rm B}T}
+\ln\frac{x_B}{1-x_B}
+W(1-2x_B)=0\, .
\end{split}
\end{equation*}

Thus, a difference between the pure-component chemical potentials shifts the equilibrium composition away from \(x_B^*=0.5\). The curvature of the free energy is given by

\[
\frac{\partial^2g}{\partial x_B^2}
=\frac{1}{x_B(1-x_B)}-2W.
\]

For \(W<2\), the free energy is strictly convex and has a unique minimum. At sufficiently large positive \(W\), the free energy becomes non-convex, indicating a tendency towards phase separation.

Figure~\ref{fig:SI_gx} shows the free-energy profiles for the symmetric and asymmetric mixtures considered in the main text (solid black lines), together with the compositions sampled during the VECI iterations. Both profiles exhibit a single minimum, and VECI converges to the corresponding equilibrium composition. These results confirm that the iterative composition adjustment identifies the thermodynamically stable equilibrium state for the systems investigated.

Although phase separation is not considered here, the Margules model illustrates how the thermodynamic landscape becomes more complex as intermolecular interactions change, motivating future extensions of VECI to systems exhibiting phase coexistence.

\section{Simulation parameters}\label{sec:SI_param}

Table~\ref{tab:protocol} of the main text summarises the simulation-window lengths and convergence criteria, while Table~\ref{tab:SI_protocol} provides the remaining parameters. All simulations employ a Langevin thermostat with a damping time of $1.0,\tau$, and atomistic, hybrid, and ideal-gas regions extending over $60$, $15$, and $15,\sigma$, respectively. The H-AdResS compensation is sampled and updated exclusively during sampling windows. During update windows, the compensation is held fixed, while reservoir particle exchange, the composition update of Eq.~\eqref{eq:update}, and molecular identity swaps in the atomistic region are enabled.

Following a composition change larger than $0.05$, the next two sampling windows are used for re-equilibration and excluded from the statistical analysis. Subsequent composition updates are performed after 4, 12, and 28 accepted sampling windows, corresponding to progressively longer sampling intervals. The lateral barostat remains active during both types of windows. Every 500 MD steps, the lateral box dimensions are rescaled according to the average virial pressure measured over the preceding 500 steps in the atomistic core ($|z|<25,\sigma$). The relative change in each lateral box length is limited to $0.002$ per rescaling.

A run is considered converged when $|\Delta_r g|<2,\sigma(\Delta_r g)$ and the additional sampling and uncertainty criteria specified in Table~\ref{tab:protocol} are satisfied. The pressure criterion is fulfilled when the difference between the average core pressure and its target is smaller than the prescribed tolerance or twice the standard error of the mean pressure, whichever is larger.

\begin{table}[h]
\caption{VECI parameters not listed in Table~\ref{tab:protocol}. Intervals in MD steps; a centred value applies to all systems. $^a$Per state point, including continuation runs.}
\label{tab:SI_protocol}
\footnotesize
\setlength{\tabcolsep}{3pt}
\renewcommand{\arraystretch}{1.1}
\begin{ruledtabular}
\begin{tabular}{lccc}
 & $A\rightleftharpoons B$ & \begin{tabular}[c]{@{}c@{}}$A\rightleftharpoons B$\\ in $s_1;s_2$\end{tabular} & $A+B\rightleftharpoons AB$ \\
\hline
Time step ($\tau$) & $0.004$ & $0.004$ & $0.003$ \\
Barostat gain ($\sigma^3/\varepsilon$) & $0.004$ & $0.004$ & $0.003$ \\
Run length ($10^5$ steps)$^a$ & $43$--$44$ & $19$--$163$ & $43$--$129$ \\
\hline
Compensation sample / update & \multicolumn{3}{c}{$10$ / $100$} \\
Reservoir exchange & \multicolumn{3}{c}{$100$} \\
Composition update, swaps & \multicolumn{3}{c}{$1000$} \\
Barostat rescaling & \multicolumn{3}{c}{$500$} \\
\end{tabular}
\end{ruledtabular}
\end{table}

\section{Binding partition function}\label{sec:bind}

The configurational contribution to the binding partition function reduces to solving this integral

\begin{equation}
    I_{\rm{bind}}=\int_0^{\infty} dr\, r^2 \exp(-\alpha (r-r_0)^2)\, ,
\end{equation}

with $\alpha=k/2k_{\rm B}T$. By variable substitution $u=\sqrt{\alpha}(r-r_0)$ and $a=\sqrt{\alpha}r_0$, we have $r=r_0+u/\sqrt{\alpha}$ and $dr=du/\sqrt{\alpha}$. The integration limits are $u=-a$ and $u\to \infty$. Then

\begin{equation}
    I_{\rm bind}= \frac{1}{\sqrt{\alpha}} \int_{-a}^{\infty} du\, \left(r_0+\frac{u}{\sqrt{\alpha}}\right)^2\exp{(-u^2)}\, .
\end{equation}

By expanding the square, we have 

\begin{equation}
    \int_{-a}^{\infty} du\, \exp{(-u^2)} = \frac{\sqrt{\pi}}{2}(1+\rm{erf}(a))\, ,
\end{equation}

\begin{equation}
    \int_{-a}^{\infty} du\, u\, \exp{(-u^2)} = \frac{1}{2}\exp{(-a^2)}\, ,
\end{equation}

and

\begin{equation}
    \int_{-a}^{\infty} du\, u^2\, \exp{(-u^2)} = \frac{\sqrt{\pi}}{4}(1+\rm{erf}(a))-\frac{a}{2}\exp{(-a^2)}\, . 
\end{equation}

By substituting, we have

\begin{equation}
    I_{\rm bind} = \frac{\sqrt{\pi}}{4\alpha^{3/2}}(1+2\alpha r_0^2)[1+\rm{erf}(\sqrt{\alpha}r_0)]+\frac{r_0}{2\alpha}\exp{(-\alpha r_0^2)}\, .
\end{equation}

Now, the Gaussian has a width $1/\sqrt{\alpha}$. That means that as $\sqrt{\alpha}$ grows, the distribution becomes more localised around $r=r_0$. We can take the approximation $\sqrt{\alpha}r_0\gg 1$, which gives, $\rm{erf}(\sqrt{\alpha}r_0)\approx 1$ and $\exp{(-\alpha r_0^2)}\approx 0$, then

\begin{equation}
    I_{\rm bind} = \frac{\sqrt{\pi}}{2\alpha^{3/2}}(1+2\alpha r_0^2)\, .
\end{equation}

\section{Association reaction: pressure and solvent affinity}

To assess the relative contributions of solvent interactions and pressure to the association equilibrium $A+B\rightleftharpoons AB$, we repeated the VECI calculations at three solvent mole fractions, $x_S=0.25$, 0.45, and 0.75, varying the target pressure and solvent affinity $k_{\rm B}T=1.5,\varepsilon$, $\mu_{AB}^{(0)}=0$.

\begin{figure}[t]
\centering
\includegraphics[width=\columnwidth]{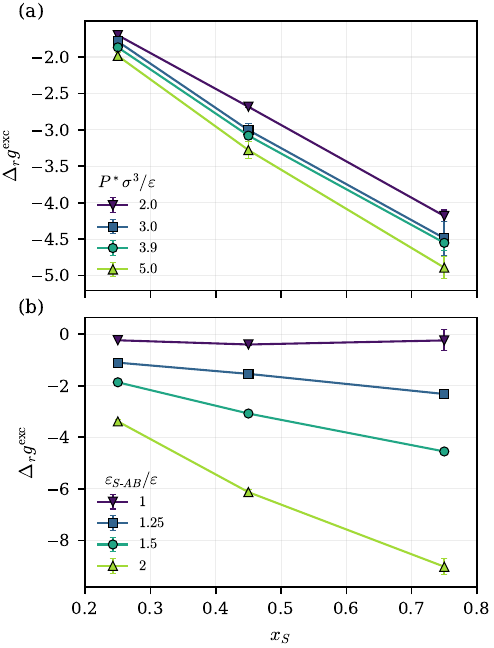}
\caption{Excess contribution to the reduced association free energy, $\Delta_r g^{\rm exc}=\Delta_r\mu^{\rm exc}/k_{\rm B}T$, as a function of the solvent mole fraction $x_S$, at $k_{\rm B}T=1.5,\varepsilon$. \textbf{(a)} Results at four reduced pressures, $P^*=P\sigma^3/\varepsilon=2.0$, 3.0, 3.9, and 5.0, with $\varepsilon_{S\text{-}AB}=1.5\, \varepsilon$. \textbf{(b)} Results for four solvent affinities, $\varepsilon_{S\text{-}AB}/\varepsilon=1.0$, 1.25, 1.5, and 2.0, at $P^*=3.9$. Lines are guides to the eye. Error bars indicate the standard error estimated from the sampling windows of each simulation.}
\label{fig:SI_robust}
\end{figure}

Figure~\ref{fig:SI_robust}(a) shows the excess contribution to the reduced association free energy, $\Delta_r g^{\rm exc}$, at four reduced pressures, $P^*=P\sigma^3/\varepsilon=2.0$, 3.0, 3.9, and 5.0, for $\varepsilon_{S\text{-}AB}=1.5,\varepsilon$. Across these conditions, the density of the atomistic region ranges from 0.72 to $0.86,\sigma^{-3}$, and the system remains a homogeneous fluid. Increasing the pressure from $P^*=2.0$ to 5.0 decreases $\Delta_r g^{\rm exc}$ by approximately 0.3 at $x_S=0.25$ and 0.7 at ($x_S=0.75$). In comparison, increasing the solvent fraction from $x_S=0.25$ to 0.75 decreases by approximately 2.5–2.9 across the four pressures. Thus, pressure affects the magnitude of the excess contribution, but the strong dependence on solvent composition persists throughout the investigated pressure range.

To examine the role of preferential solvent interactions, Fig.~\ref{fig:SI_robust}(b) shows $\Delta_r g^{\rm exc}$ at $P^*=3.9$ for different $S–AB$ affinities. For the reference interaction strength, $\varepsilon_{S\text{-}AB}=\varepsilon$, the excess contribution remains close to -0.3 and is nearly independent of the solvent fraction. Increasing $\varepsilon_{S\text{-}AB}$ makes $\Delta_r g^{\rm exc}$ progressively more negative and strengthens its dependence on $x_S$. These results show that the solvent-induced shift toward association is primarily governed by preferential intermolecular interactions, with pressure exerting a smaller, secondary influence under the conditions investigated.

\end{document}